\documentclass[aps,nofootinbib,twocolumn]{revtex4}

\usepackage{amsmath,bbm}
\usepackage{amssymb}
\usepackage{mathrsfs}
\usepackage{mathtools}
\usepackage{amsthm}
\usepackage{simplewick}
\usepackage{xcolor}
\usepackage{verbatim}
\usepackage{bm}
\usepackage{subfigure}
\usepackage[pdftex]{graphicx}
\usepackage{hyperref}
\hypersetup{
	colorlinks=true,
	linkcolor=blue,
	filecolor=magenta,      
	urlcolor=cyan,
}

\newcommand{\be}{\nopagebreak[3]\begin{equation}}
\newcommand{\ee}{\end{equation}}
\newcommand{\ba}{\nopagebreak[3]\begin{eqnarray}}
\newcommand{\ea}{\end{eqnarray}}

\DeclareFontFamily{U}{rsfs}{}         
\DeclareFontShape{U}{rsfs}{m}{n}{<5> rsfs5 <6><7> rsfs7          %
  <8><9><10><10.95><12><14.4><17.28><20.74><24.88> rsfs10}{}     %
\DeclareMathAlphabet{\mathfs}{U}{rsfs}{m}{n}                     %
\newcommand{\mfs}[1]{\mathfs {#1}}                               %
\newcommand{\n}{{\nonumber}}

\newcommand{\sT}{{\mfs T}}

\newcommand{\sN}{{\mfs N}}

\newcommand{\sO}{{\mfs O}}

 \usepackage{braket}

\usepackage{braket}

\begin{document}

\title{Quantum measurements, causality, and semiclassical gravity.}

\author{Alejandro Perez}
\email{perez@cpt.univ-mrs.fr}
\affiliation{{Aix-Marseille Universit\'e, Universit\'e de Toulon, CNRS, CPT, Marseille, France}}

\author{Daniel Sudarsky}
\email{sudarsky@nucleares.unam.mx}
\affiliation{Instituto de Ciencias Nucleares,
Universidad Nacional Aut\'onoma de M\'exico, M\'exico D.F. 04510, M\'exico}

\date{\today}


\begin{abstract} 

The occurrence of situations in which the (renormalized) expectation value of the energy-momentum tensor
 violates energy conditions  is by now quite familiar from contexts involving black holes or the Casimir effect. The question of their relevance for the description of such situations through the use of semiclassical gravity remains an issue of some contention. A central question in this discussion, long considered technically difficult, was the evaluation of the corresponding uncertainties. We believe that our recent work on the subject, based on the operator product expansion  formalism, offers a rather attractive solution in terms of a covariantly defined, explicit, and relatively easy-to-use procedure.

However, one of the features of this solution is the existence of states for which the resulting nominal quantum uncertainties become negative. In our view, this provides a further indication (beyond, say, the issues raised in {\em Impossible Measurements in QFT} \cite{Sorkin:1993gg}) that the interpretational standing of quantum field theory requires a rather deep and extensive analysis, and likely a complete reformulation, before it can be regarded as satisfactory.

In this letter, we make use of a setting in which the issue of superluminal signalling can potentially arise in order to demonstrate the relevance of states with unusual values of both the renormalized expectation value of the energy-momentum tensor and the corresponding quantum uncertainties. These conclusions serve to replace the view of negative energies in QFT as perhaps an unexpected and surprising feature with one in which they are recognized as an absolute necessity. At the same time, this places them on a par with similar results for higher-order quantities, including the even more perplexing signs of the renormalized quantum uncertainties.
We will briefly discuss the perspective one might adopt regarding this question.
\end{abstract}

\maketitle

 The analysis  of  situations  in the context of quantum field theory (QFT) in curved spacetimes often ignore the effects of measuring devices. This probably reflects, at least in part, the fact that the measurement problem in such contexts raises numerous additional issues beyond those encountered in non-relativistic settings, as illustrated, for instance, in \cite{Sorkin:1993gg} and, more recently, in \cite{Mari:2015qva, Danielson:2021egj,  Avila:2022sda}. One very interesting  and  early exception is the seminal work \cite{Unruh:1983ms}, in which the interaction of an accelerated detector with a quantum field initially in the Minkowski vacuum is analyzed. 

This work helped clarify, in particular, the significance of the Unruh effect and, more generally, illustrated the fact that the notion of  particle becomes a relative one in the context of QFT in generic spacetimes. Furthermore, it showed how to think about notions such as particle emission and absorption events, and how to provide mutually consistent accounts of these processes from different perspectives. This is illustrated, for instance, by the accounts of bremsstrahlung from the accelerated observer's standpoint \cite{Higuchi:1992td}, as well as by the uncovering of the close relationship between the instabilities of accelerated protons and neutrons \cite{Vanzella:2001ec}.

In a recent work \cite{Garcia-Chung:2021map}, this setting was revisited, focusing on an aspect that had previously been left untreated: the back-reaction effects of the detector's excitation on the state of the quantum field in regions outside the causal future of the detector's worldline. The results indicate that, when considering the state resulting from the detector-field interaction, after projecting onto the sector corresponding to an excited detector, the expectation value of the energy-momentum tensor differs from that corresponding to the vacuum state, even in regions outside the causal influence of the detector. 
If combined with the equations of semiclassical gravity, this result could open a channel for superluminal signaling as  changes in the expectation value of the energy-momentum tensor would, in principle, be directly observable through the classical curvature of the spacetime metric. Whether this issue transcends semiclassical gravity is not entirely trivial. This will be touched upon later.

The purpose of the present work is  twofold.    On the one hand  we revisit the  analysis  in  \cite{Garcia-Chung:2021map},  from the perspective of the Minkowski Fock representation which due to covariance and locality allows for straightforward characterization of the expectation value of the energy-momentum tensor everywhere in the most general situation of a measurement involving a local interaction. 
 This 
  includes the particular case of Rindler accelerated observers  that motivated the analysis in the first place.  Moreover,  we consider, at the same time and for this specific situation, the quantum uncertainties of the energy-momentum tensor in the relevant states, employing the techniques recently developed in \cite{Perez:2025tvg} and formulated using the operator product expansion, as considered in \cite{Hollands:2023txn}.%

We will see that, even when the expectation value of the energy-momentum tensor is non-vanishing in regions causally disconnected from the local measurement, its fluctuations in the resulting state are large, being of the same order of magnitude as its expectation value. This casts doubt on the applicability of semiclassical gravity to such states and provides a natural resolution of the apparent causal inconsistency.

The  second   aim is  to  consider  that  thought experiment, together with the standard no-signaling theorem and the statistical interpretation of expectation values of observables,   and to   show  that  straightforward considerations imply that certain classically positive-definite quantities must  acquire negative renormalized expectation values in the quantum theory. This offers an intuitive understanding of the well-known violations of energy conditions in QFT 
{(and their   inevitability,   see \cite{EpsteinGlaserJaffe1965}),  } as well as of the negativity of quantum uncertainties in suitable quantum states.    


%
%

Let us specify  the setting of our though experiment.  Following the notation of \cite{Avila:2022sda} we have an Unruh-DeWitt detector \cite{DeWitt:1980hx} modelled by a two level system with basis  $\ket{\pm }$ with hamiltonian $H_{\rm D}=\Omega A^\dagger A$ where $A$ and $A^\dagger$ are lowering and raising operators such that $H_{\rm D}\ket{+}=\Omega \ket{+}$ and $H_{\rm D}\ket{-}=0$.   We define an interaction with the scalar field via the interaction Hamiltonian density: 
\be
{\cal H}^{f}_{\rm I}(x)=\epsilon\left[\overline f(x)  A + f(x)  A^\dagger\right] \phi(x),
\ee
where $f$ is a function of compact support describing the locality of the measuring process and $\epsilon$ a small parameter.  Note that  as the    above expression refers to the  interaction  picture the  phase factor that comes from free evolution of $A$  has been  absorbed  in the function  $f$.   

In the interaction picture the measurement process can be seen as an unitary evolution of an initial state $\ket{\psi_{in}}\equiv \ket{- } \otimes  \ket{0}$
where the detector is prepared in its ground state $\ket{- }$ and the field is in the Minkowski vacuum $\ket{0}$.  The state in the asymptotic future is 
\be\label{outy}
\ket{\psi_{\rm out}}=T\left(e^{-i\int {\cal H}^f_{\rm I}(x) dx^4}\right)\ket{\psi_{\rm in}}
\ee
which to leading order in $\epsilon$ gives
\begin{widetext}
\be\label{main}
\ket{\psi_{\rm out}}=\ket{- }\otimes \ket{0}-i \epsilon\   \ket{+ } \otimes\int f(x) \phi(x) \ket{0} dx^4-\frac{\epsilon^2}{2}  \ket{- } \otimes \underbrace{\int \overline f(y) f(x) T\left[\phi(y)\phi(x)\right] \ket{0} dx^4 dy^4}_{ \left[\phi(\overline f)\bullet \phi(f)\right]_T}+ \sO(\epsilon^3),
\ee
\end{widetext}
where we introduced the notation $\left[\phi(\overline f)\bullet \phi(f)\right]_T$ for the time ordered smearing.
%

Let us now analyze the  renormalized  expectation value of the energy momentum tensor and the corresponding  fluctuations. 
We are interested in computing 
 \be \label{renphiEMT} 
   \langle \psi | T_{ab} (x))  | \psi \rangle_{\rm ren}   =  \lim_{x  \to x' } {\sT}_{ab'}   [  \langle \psi | :   \phi(x) \phi(x') : | \psi \rangle   ] \n 
  \ee
 where  $: :$  stands for the  normal   ordering  (associated  with the Minkowski vacuum)   and ${\sT}_{ab'}$  is a suitable differential operator acting at the tangent planes of the 2-points
 designed to recover the energy momentum tensor in the coincidence limit. Normal ordering corresponds to the   covariant   recipe  in this case.

For points $x,y\notin J^+({\rm supp(f)})$, the no-signaling theorem gives 
\be
\braket{\psi_{\rm out} |:\phi(x)\phi(y):|\psi_{\rm out}}|_{x,y\notin J^+({\rm supp(f)})}=0.
\ee
which, according to the definition of the renormalized energy momentum tensor above, implies
\be
   \braket{\psi_{\rm out} |T_{\mu\nu}(x)|\psi_{\rm out}}^{ren}_{x\notin J^+({\rm supp(f)})} =0.
\ee
The above  causality constraints are explicitly verified in {\eqref{sm1}}.
We next explore renormalized expectation values of the energy momentum tensor at $x\notin J^+({\rm supp(f)})$ for the two possible outcomes when an observer near the Unruh-DeWitt detector decides to turn on the apparatus and make an observation.

%
%

We first turn our attention to the situation in which the detector is observed in the exited state. The state after the measurement is given by
\setcounter{equation}{14}
\ba\label{fiftteen}
 \ket{\psi_{+}}&=&\frac{{{ }} \braket{+|\psi_{\rm out}}}{|\!|\!\braket{+|\psi_{\rm out}}\!|\!|},
\ea
which results  from  projecting  the state   \eqref{main}onto $\bra{+}$  so  that
\begin{widetext}
\be
\braket{+|\psi_{\rm out}}=-i \epsilon \int f(x) \phi(x) \ket{0} dx^4+i\frac{\epsilon^3}{6} \int f(x_1)\overline f(x_2)f(x_3)T\left[\phi(x_1)\phi(x_2)\phi(x_3)\right] dx_1^4dx_2^4dx_3^4 \ket{0} +\cdots
\ee
\end{widetext}
To leading order in $\epsilon$, the corresponding probability for this outcome   is
$p_+\equiv { |\!|\!\braket{\psi_+|\psi_{\rm out}}\!|\!|}^2=\epsilon^2 W(\overline f, f)$ where $W(\overline f, f)\equiv \braket{0|\phi({\overline f})\phi({f}) |0}$ and $\phi(f)\equiv \int f(x) \phi(x) dx^4$.
At leading order in $\epsilon$, the renormalized expectation value of the energy momentum tensor in this state is (see{\eqref{sm2} in the supplemental material  for the explicit calculation):
\begin{widetext}
\be
{  \langle \psi_+ | T_{ab} (x) | \psi_+ \rangle_{\rm ren}\equiv  \lim_{x'  \to x}   \frac{ {\sT}_{ab'} \left(\overline{ W(f,x)}W(x',f)+\overline{W(x',f)}W(x,f)\right) }{|W(\overline f, f)|}+\sO(\epsilon^2)},
\ee
\end{widetext}
with $W(x ,f)\equiv  \braket{0|\phi(x)\phi({f}) |0}.$

Instead of dealing with the energy momentum tensor, and having in mind an illustrative example of the calculation of fluctuations, we will compute the fluctuations of the simpler quantity $\braket{\psi_{+}|\phi(x)^2|\psi_{+}}_{\rm ren}$ (however it  should be clear that  completely analogous  results  would be  obtained  when considering the energy momentum tensor). Thus we need to consider
\setcounter{equation}{22}
\ba
&& \braket{\psi_{+}|\phi(x)^4|\psi_{+}}_{\rm ren}\equiv \\ && \n  \lim_{x_1,x_2, x_3\to x}\braket{\psi_{+}|:\phi(x)\phi(x_1)\phi(x_2)\phi(x_3): |\psi_{+}},
\ea
which vanishes at the order $\epsilon^0$ due to the fact that to leading order the state $\ket{\psi_+}$ is a one particle state. As a consequence, the leading contribution to the fluctuations, for points $x\notin J^+({\rm supp(f)})$, is
\begin{widetext}
\be\label{24}
{\braket{\psi_{+}|\phi(x)^4|\psi_{+}}_{\rm ren}-\braket{\psi_{+}|\phi(x)^2|\psi_{+}}_{\rm ren}^2\approx-\braket{\psi_{+}|\phi(x)^2|\psi_{+}}_{\rm ren}^2 \approx- 4\frac{|W(x, f)|^4}{|W(\overline f,f)|^2} +\sO(\epsilon^2),}
\ee
\end{widetext}
where the approximate sign encodes the fact that we are neglecting corrections of order $\epsilon^2$.  Hence, the state  corresponding to  a detector excitation has large $\phi^2(x)$ quantum fluctuations (i.e. of the same order of magnitude as the corresponding expectation value). In addition they are negative definite. Hence, we face a situation where, according to the criteria discussed in \cite{Perez:2025tvg}, semiclassical analysis should not be trusted.

%
We now consider the case where the detector is  found  in the ground state after observation. The state of the scalar field in that case  (to next to leading order in $\epsilon$) is
\setcounter{equation}{28}
\begin{widetext}
\ba\label{tweni5}
\ket{\psi_{\rm -}}\equiv \frac{\braket{-|\psi_{\rm out}}}{|\!|\!\braket{-|\psi_{\rm out}}\!|\!|} 
 =\frac{{\ket{0}-\frac{\epsilon^2}{2} \left[\phi(\overline f)\bullet \phi(f)\right]_T \ket{0} + \frac{\epsilon^4}{4!} \left[\phi(\overline f)\bullet \phi(f)\bullet \phi(\overline f)\bullet \phi(f)\right]_T \ket{0} +\sO(\epsilon^6)}}{\sqrt{1-{\epsilon^2}W(f, \overline f)+\cdots}},
\ea
\end{widetext}
where the notation introduced in (\ref{main}) for time-ordered smearing is used.
 The probability for such an observation is:
\be\label{pm}
p_{-}\equiv |\!|\!\braket{\psi_-|\psi_{\rm out}}\!|\!|^2=1-{\epsilon^2}W(f, \overline f).
\ee

The renormalized expectation value of the energy momentum tensor in this state is
\begin{widetext}
\be
{  \langle \psi_- | T_{ab} (x))  | \psi_- \rangle_{\rm ren} \equiv -\frac{\epsilon^2}2 \lim_{x  \to x' }   { {\sT}_{ab'}  \left(W(x, f)\overline{W(f, x')}+\overline{W(f,x)}W(x',  f)+c.c.\right) }+\sO(\epsilon^4)}
\ee
\end{widetext}
For points $x\notin J^+({\rm supp(f)})$, one has {(see \eqref{sm3})}.
\be
{\braket{\psi_{-}|\phi(x)^2|\psi_{-}}_{\rm ren} =-2\epsilon^2 |W(f,x)|^2+\sO(\epsilon^4),}
\ee
and
\ba\label{33}
\braket{\psi_{-}|\phi(x)^4|\psi_{-}}_{\rm ren}-\braket{\psi_{-}|\phi(x)^2|\psi_{-}}_{\rm ren}^2 =
\\ \n = \braket{\psi_{-}|\phi(x)^2|\psi_{-}}_{\rm ren}^2+\sO(\epsilon^6).
\ea
Thus, as in the previous alternative,  the energy momentum fluctuations are large.

We remark here that, as discussed in \cite{Garcia-Chung:2021map}, the renormalized expectation values in
the state $  |\psi_{+} \rangle  $   
as well as in  $  |\psi_{-} \rangle $
differ from the corresponding quantity in the Minkowski vacuum outside the causal support of the detector (i.e. regions outside of $J^{+}({\rm supp}(f))$). 
As it is well known no conflict with causality exists  if  $\braket{T_{ab}}$  is interpreted as the statistical mean of the result of a large number of repeated versions of the present experiment. The basic reason behind this result  is the standard no signaling theorem  (respected by the renormalization procedure)  which  ensures that for points $x\not\in J^{+}({\rm supp}(f))$  \ba \label{totEV}&& \braket{0| T_{\mu\nu}(x)|0}_{\rm ren}=0=\\ \n && =   p_+    \braket{\psi_{+} |T_{\mu\nu} (x)|\psi_{+}}_{\rm ren} +   p_-\braket{\psi_{-} |T_{\mu\nu} (x)| \psi_{-}}_{\rm ren}.
\ea
  This condition is explicitly veryfied { in  \eqref{ee1} of the supplemental material}.  
  
Note that if a measurement process—associated with a local observer carrying an Unruh-DeWitt detector—can excite the vacuum into states with positive renormalized expectation values of a given component of the energy-momentum tensor, then the same process must also have a non-vanishing probability of producing states for which the renormalized expectation value of that component is negative. We conclude that the existence of negative renormalized energies (or, more generally, violations of energy conditions) is a fundamental necessity if such quantities are measurable and superluminal signaling is to be avoided. 
 
 This  result  might be considered  as being in  some tension  with the existence of  smeared   energy  lower  bounds  (or average energy conditions)  such as  those discussed in \cite{EpsteinGlaserJaffe1965, Tipler:1978zz, Ford:1995wg}.  The   conclusion  we  draw   is that  for  every  such   average energy bound,   there must be a corresponding upper energy bound   associated with physically accessible  states \footnote{Strictly speaking,  considerations  such  as those   presented  in connection with eq.  \eqref{35}   involve   also  the  estimates of the corresponding probabilities,   so the  relations  between  the  bounds might not be   straight forward,  however as probabilities  must be positive, the existence of    states  with negative renormalized  expectation   values of the   mentioned quantities,     seems inescapable  }.   We view this  conclusion as  providing a pessimistic outlook for the possibility of  establish much more general  average energy bounds,  particularly  for cases involving  arbitrarily large  smearing regions,   as under  such conditions it  does not seem plausible that the corresponding upper  bounds can exist for  the   integrated  energy momentum components.

 The no signaling theorem in the present setting also constraints the renormalized  quantum uncertainties  of  any  local observable  $O$  supported in a region outside of  $J^{+}({\rm supp}(f))$ whose renormalized uncertainty happens to be zero in  the Minkowski vacuum.  Indeed, the interaction of the Unruh-DeWitt detector produces two alternative outcomes such that 
 \begin{widetext}
\ba\label{35}
  \!\! p_+\! \braket{\psi_+|\!\!\left[O\! -\! \braket{\psi_+|O|\psi_+}_{\rm ren}\right]^2\!|\psi_+}_{\rm ren }\!\!+ p_- \!\braket{\psi_-|\!\!\left[O\!-\! \braket{\psi_-|O|\psi_-}_{\rm ren}\right]^2\!|\psi_-}_{\rm ren }\!\! =  - p_{+}
\braket{ \psi_+|O|\psi_+}^{2}_{\rm ren} -p_{-} \braket{\psi_-|O|\psi_-}^{2}_{\rm ren}
 \ea
\end{widetext}
 This  applies  in particular to  the case of  the energy momentum tensor,  and   implies the necessity of negative renormalized uncertainties in quantum measurements.  
 

Following  and  generalizing the  previous   analysis we can  argue that   one  of the   requirements  for  avoiding predictions  of superluminal signaling  if  we  take  $ \braket {\psi |A| \psi}_{ren}$  for   a certain  class  ${\cal A}$  of   Hermitian  operators   as  the true  observables of  the theory,  is that  for all     $ A \in {\cal A}$  for which the     $ \braket{0 |A| 0}_{ren} =0 $ (where  $| 0 \rangle  $ is the vacuum),  and  states  $| \xi  \rangle  $   (accessible from the vacuum  by  local  physical procedures)    for which    $ \braket{\xi |A| \xi}_{ren} > 0 $ ,  there must  exist states   $| \chi \rangle  $  (also  accessible from the vacuum)   for  which   
$ \braket{ \chi | A| \chi }_{ren} <  0$.  This,   in particular,    indicates the necessity of states for  which  the renormalized   energy momentum tensor violates energy conditions (including  the existence of  states  with negative   energy densities as perceived  by  certain   observers). This  also indicates   for   every    choice of local tetrads  $ \lbrace e^{I}_a  \rbrace$ that there   should be states  $ |\xi \rangle$  such that  the  components  $   T^{IJ} (x) = e^{I}_a e^{J}_bT^{ab}( x) $  of the  energy momentum tensor  satisfy  $ \braket{ \xi |  T^{IJ} (x)  T^{KL} (x)
 |\xi }_{ren} < 0 $,  and thus,   states for which the renormalized uncertainties  would be negative.

 However,  as  noted in \cite{Garcia-Chung:2021map}, that   a conflict with causality  does arise if instead we consider the naive semiclassical recipe to estimate  the gravitational back reaction of the space-time geometry. In that  setting  a change  in the state of the quantum field from the vacuum into  either  of  the  states $\ket{\pm}$  becomes in principle directly observable in the local geometry whose back reaction is sourced by $\braket{\psi_{\pm}|T_{\mu\nu}| \psi_{\pm}}_{\rm ren}$ ---for instance through  the measurement of the geodesic deviation  of  ``test  particles"--- thus opening a channel for super-luminal signaling.   In  response to this observation,  we  might  adopt   the view that semi-classical  gravity cannot be trusted, and  one    could argue that  this  is so   because the  corresponding   quantum uncertainties  in   eq. \eqref{24}  or eq. \eqref{33}   are  large. 

Alternatively  we  might continue to  trust  semi-classical   gravity despite the large uncertainties   but relying on a  rather  strict specification of  which state must be used in computing the  renormalized   expectation value of the energy momentum tensor as  envisioned in the    approach taken in \cite{Mucino:2025rxq} whereby  the  semi-classical   framework     must be   viewed as  endowed  with a precise  specification of  the  state  to   be   used   in  the   evaluation the RHS  of the  semi-classical  Einstein's     equation.    More   concretely one   must specify  which  among the many  hypersurfaces  $ \Sigma$  passing through the  event $x$,  is the one  whose  associated  quantum  state   occurs in the  expression of    $ \braket{\psi_\Sigma | T_{ab} ( x) | \psi_\Sigma} $.  Needless is to say such   specification  should not break    general  covariance   and thus  the natural one adopted in  \cite{Mucino:2025rxq}  is to use the state  associated  with  $\Sigma  = \partial  J^{-} (x) $.

 Finally   we   speculate  that   the  notion  of negative uncertainties  may be given  sense (at least  while  a  firmer  and more  satisfying interpretational framework is  developed,  possibly in conjunction  with a clarification of the ontological  questions afflicting QFT  \cite{Rohrlich:1996qm}) as  a simple  characterization of  the  comparison of uncertainties with a   standard set  by those of the vacuum  state, (or the local  freely falling vacuum,  whichever  the case). That is,    we can  view  the   negative uncertainties   in  say $ T_{IJ} (x)$,  as  indicating the state in question has   lower  uncertainties in the   quantity at hand,   than  those of the corresponding  reference state.    On the other hand,    when   attempting to deal with the measurement problem  both in   non-relativistic quantum  theory and in relativistic  settings,   one is  often driven to a modified  interpretational frameworks  where,   in  principle,    the  identification of  squared  amplitudes  as  probabilities is not longer automatic,  or  the   usual eigenstate -eigenvalue  might not be  taken as  universally  valid \cite{Gilton2016WhenceTE}.
Clearly  further exploration of these issues  is  required.

 \subsection{Acknowledgements}

We thank  Elias Okón,  Martín Widemann and  Ricardo Muciño as well as  B. Kay and  B.  Ju\'arez  for useful  discussions .

\clearpage

\begin{widetext}
\begin{appendix}
\begin{center}
\LARGE{\bf Suplemental Material}
\end{center}

\section{Details on the renormalization of the energy momentum tensor}

\begin{figure}[h] \centerline{\hspace{0.5cm} \(
\begin{array}{c}
\includegraphics[width=7cm]{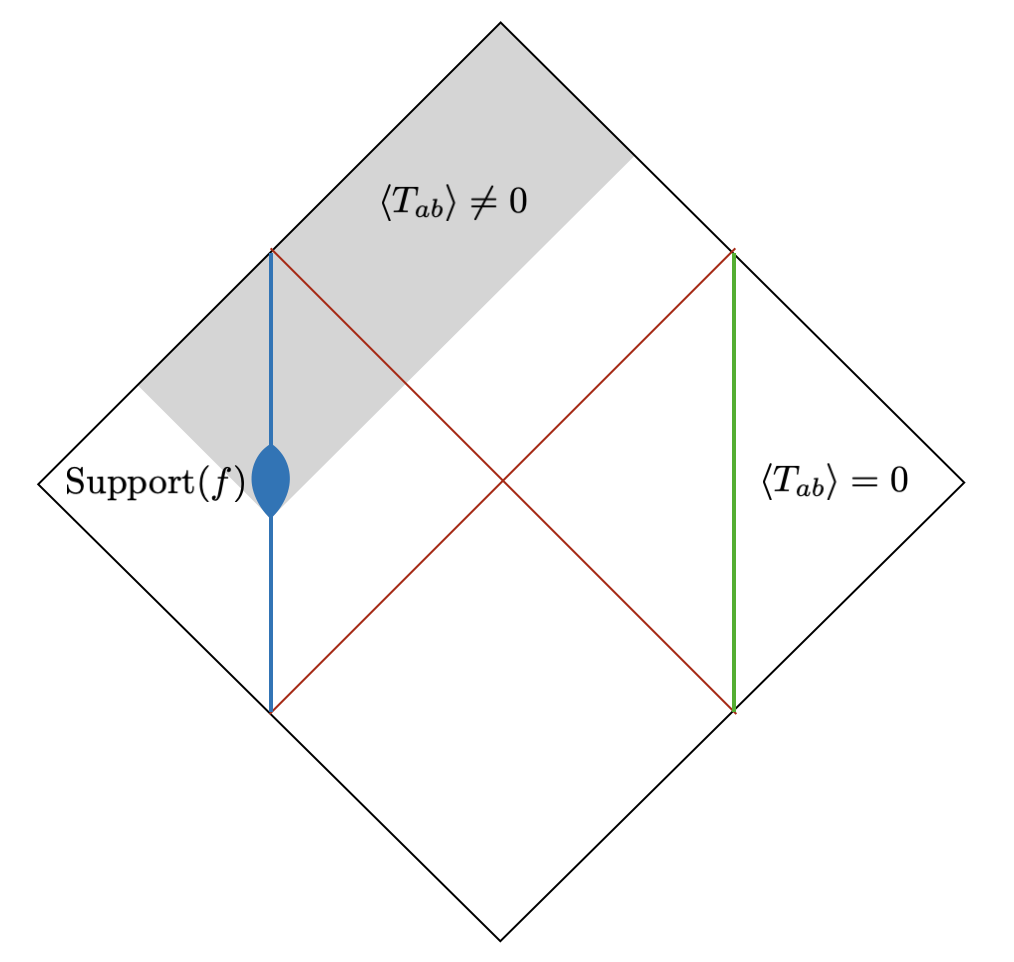} \end{array}
\ \ \ \ \ \ \ \ \ \ \ \ \ \ \ \ \ \ \ \ \ \ \ \ \ \ \ \ \ \ \begin{array}{c}
\includegraphics[width=5cm]{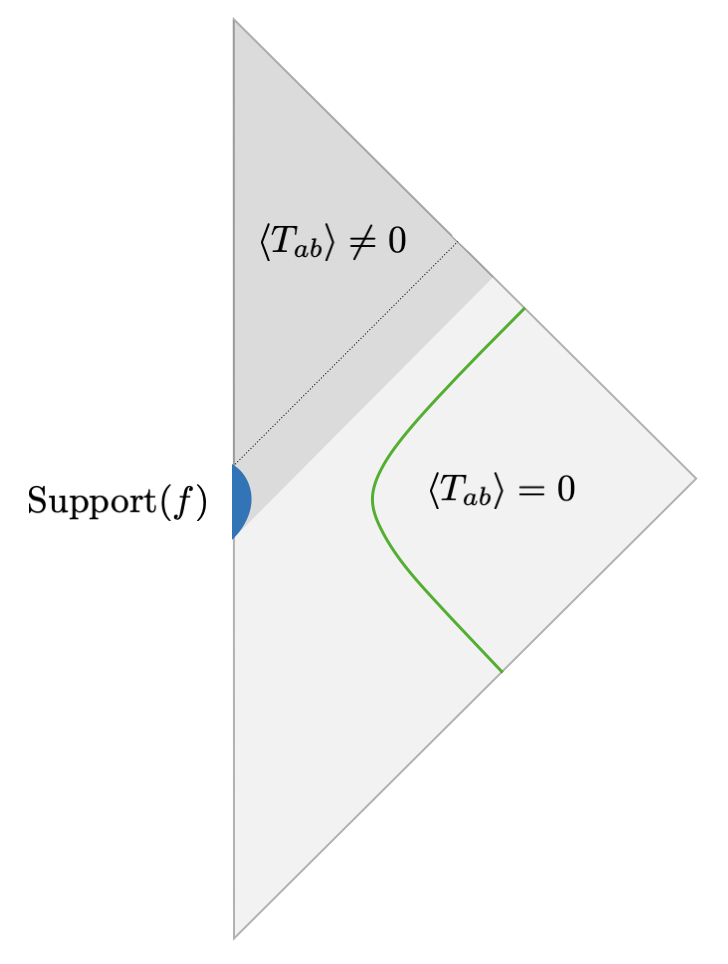} \end{array}
 \)}
\caption{The natural context whereto place the discussion of this letter is the Unruh effect; left panel. Lorentz invariance and locality allows to picture the situation as in the Penrose diagram on the right. 
}
\label{ABp}
\end{figure}

We are interested in computing 

 \be \label{renphiEMT} 
   \langle \psi | T_{ab} (x))  | \psi \rangle_{\rm ren}   =  \lim_{x  \to x' } {\sT}_{ab'}   [  \langle \psi | :   \phi(x) \phi(x') : | \psi \rangle   ] \n 
  \ee
 where  $: :$  stands for the  normal   ordering  of the  quantity  inside  and  with   the differential operator ${\sT}_{ab'}$  acting at the tangent planes of the  2-points,   given by:
     \ba \label{renphiEMT} 
 {\sT}_{ab'}
  &=&   \nabla_a \nabla_{b'} - \frac{1}{2} g_{ab'}g^{cd'} \nabla_c \nabla_{d'}  - \frac{1}{2} g_{ab'} m^2  
\ea
with $g_{a{b'}}$ representing the parallel transport operators along the unique geodesic connecting the points $x$ and $x'$ within a common convex neighbourhood.


We define  for  convenience;
\be
W(x,y)\equiv \braket{0|\phi(x)\phi(y)|0}\ \ \ {\rm and}\ \ \ W_{ T}(x,y)\equiv \braket{0|T[\phi(x)\phi(y)]|0}.
\ee
We are interested in computing first 
\ba\label{barcelona}
&& \braket{\psi_{\rm out} |:\phi(x)\phi(y):|\psi_{\rm out}}=\n  \\&&   =\epsilon^2 \braket{0| \phi(\overline f): \phi(x)\phi(y): \phi(f)|0} \n \\ && -\frac{\epsilon^2}{2}  \int \left[  \overline f(z) f(w) \braket{0|: \phi(x)\phi(y):  T\left[\phi(z)\phi(w)\right]  |0}+ \cdots \right] dz^4 dw^4+\cdots\n \\
&& =\epsilon^2 \left(I_1(x,y)-\frac{I_2(x,y)}{2}\right)+\cdots.
\ea
Defining $\ket{f}\equiv \phi(f)\ket{0}$ with $\phi(f)=\int \phi(z) f(z) dz^4$,   we evaluate:
\be
I_1(x,y)\equiv \braket{f|:\phi(x)\phi(y):|f}=\braket{0| \phi(\overline f): \phi(x)\phi(y): \phi(f)|0}.
\ee
Using the Wick theorem we get only two contractions as the one involving the two fields involving derivatives vanishes due to the normal ordering.
We find, 
 \ba
I_1(x,y)=\braket{f|:\phi(x)\phi(y):|f}&=&\braket{0| \phi(\overline f) \phi(x)|0} \braket{0 |\phi(y) \phi(f)|0}+
\braket{0| \phi(x) \phi(f) |0} \braket{0 | \phi(\overline f)\phi(y) |0}=\n 
\\
&=&  W(\overline f,x) W(y,f)+ W(x,f) W(\overline f,y)\n \\
&=&  \overline {W(x, f)} W(y,f)+ W(x,f) \overline{W(y, f)}\ea
where we have   defined
\be
W(f,x)\equiv \int W(z,x) f(z) dz^4 \ \ \ {\rm and} \ \ \ W(x,f)\equiv \int W(x,z) f(z) dz^4 
\ee
Let us now compute $I_2(x,y)$. Again the Wick theorem leads to
\ba
&&I_2(x,y)\equiv \int \overline f(z) f(w) \braket{0|: \phi(x)\phi(y):  T\left[\phi(z)\phi(w)\right]  +\cdots  |0} dz^4 dw^4= \\
&&\n  =\int \overline f(z) f(w) \left[\braket{0|: \phi(x)\phi(y): \phi(z)\phi(w)  |0}+\braket{0|  \phi(z)\phi(w) : \phi(x)\phi(y):  |0}\right] dz^4 dw^4,
\ea
due to the presence of the normal ordering that eliminates the contraction where the time ordering of $z$ and $w$ would matter \footnote{The time order product is relevant in principle in the term of the Wick expansion that contains $\braket{0| T\left[\phi(z)\phi(w)\right] |0}$ which is  multiplied by $\braket{0|:\phi(x)\phi(y):|0}=0$.}.
We have then
\ba
&&I_2(x,y)= \int \overline f(z) f(w)  \left[\braket{0|: \phi(x)\phi(y): \phi(z)\phi(w)  |0}+\braket{0|  \phi(z)\phi(w) : \phi(x)\phi(y):  |0}\right]  dz^4 dw^4= \\ && = W(x,\overline f) W(y,f)+ W(x,f) W(y, \overline f)
+ W(\overline f, x) W(f, y)+ W(f,x) W(\overline f,y)\n 
\ea
%
If we consider  points  $x, y\notin J^+({\rm supp(f)})$  (i.e  that  are causally disconnected from the support of $f$ and thus the apparatus interactions) we get
\be\label{segunda}
I_2(x,y)|_{x,y\notin D[{\rm supp(f)}]}=2  \overline{W(x,f)} W(y,f)+2  W(x,f) \overline{ W(y,f)}=2 I_1(x,y).
\ee
Thus, equations \eqref{segunda} imply that \eqref{barcelona} vanishes to the order we are working. That  is
\ba\label{ee1}
&& \braket{\psi_{\rm out} |:\phi(x)\phi(y):|\psi_{\rm out}}|_{x,y\notin J^+({\rm supp(f)})}=0, 
\ea
which, according to \eqref{renphiEMT}, implies
\be
 \braket{\psi_{\rm out} |:T_{\mu\nu}(x):|\psi_{\rm out}}_{x\notin J^+({\rm supp(f)})}=0
\ee
This is consistent with the   standard   result  known  as  the no-signaling theorem,  which the  above calculation  explicitly shows is not  affected  by the renormalization procedure (and the fact that,  strictly speaking the object of interest is not a bonafide operator).      We next  explore   renormalized  expectation value of the  energy momentum tensor at events casually disconnected from the apparatus actions \footnote{ In this part of the analysis  we  will resort to the usual textbook   reduction recipe  for dealing with measurements in  quantum theory,   ignoring, for the moment,   the   associated conceptual difficulties. }.

%
\subsection{The energy momentum tensor and its fluctuations after the Unruh-DeWitt measurement}

\subsubsection*{Case 1: The Unruh-DeWitt detector clicks}

We first  turn  our attention to the situation in which the detector  has become exited.  The state is given by 
\ba\label{fiftteen}
 \ket{\psi_{+}}&=&\frac{\braket{+|\psi_{\rm out}}}{|\!|\!\braket{+|\psi_{\rm out}}\!|\!|}, 
\ea
where we get from  \eqref{main}  (projecting onto $\bra{+}$) that
\be
\braket{+|\psi_{\rm out}}=-i \epsilon \int f(x) \phi(x) \ket{0} dx^4+i\frac{\epsilon^3}{6} \int f(x_1)\overline f(x_2)f(x_3)T\left[\phi(x_1)\phi(x_2)\phi(x_3)\right] dx_1^4dx_2^4dx_3^4 \ket{0}+\cdots 
\ee
The  corresponding probability  for this outcome  is
\be\label{pp}
p_+\equiv {|\!|\!\braket{\psi_+|\psi_{\rm out}}\!|\!|}^2={\epsilon^2 W(\overline f,f)-\frac{\epsilon^4}{6}\left( \braket{f|{[\phi(f)\bullet\phi(\overline f)\bullet\phi(f)}]_T|0}+c.c.\right)+\sO(\epsilon^6)} .
\ee
we can write

\ba\label{pitu}
 \ket{\psi_{+}} &=& \frac{[-i \int f(x) \phi(x) \ket{0} dx^4+i\frac{\epsilon^2}{6} {[\phi(f)\bullet\phi(\overline f)\bullet\phi(f)}]_T \ket{0}+\sO(\epsilon^4)]}{\sqrt{W(\overline f,f)-\frac{\epsilon^2}{6}\left( \braket{f|{[\phi(f)\bullet\phi(\overline f)\bullet\phi(f)}]_T|0}+c.c.\right)+\sO(\epsilon^4)}}  \n
\\  &=&  {\sN_+} {[-i \phi(f) \ket{0} +i\frac{\epsilon^2}{6} {[\phi(f)\bullet\phi(\overline f)\bullet\phi(f)}]_T \ket{0}+\sO(\epsilon^4)]}.
\ea
where  in the last line we absorbed overall factors in $ {\sN}_+ $  which is  defined as      
\be {\sN}_+ = \frac {1}{\sqrt{W(\overline f,f)-\frac{\epsilon^2}{6}\left( \braket{f|{[\phi(f)\bullet\phi(\overline f)\bullet\phi(f)}]_T|0}+c.c.\right)+\sO(\epsilon^4)} }.\ee
 We consider   now   the  renormalized   expectation   value of the   energy momentum tensor to leading order in $\epsilon$.  
 Expanding \eqref{main}  we  find, 
 \be
  \ket{\psi_{+}} =\frac{-i \phi(f) \ket{0}} {\sqrt{W(\overline f, f)}}+\sO(\epsilon^2)
 \ee
 Using this we obtain,
 \ba
\braket{\psi_{+}|\phi(x)\phi(y)  |\psi_{+}}_{\rm ren}& = & \braket{\psi_{+}|:\phi(x)\phi(y): |\psi_{+}} 
\\ \n &=& \frac{  \braket{0|\phi(\overline f):\phi(x)\phi(y):\phi(f) |0} }{|W(\overline f, f)|}+\sO(\epsilon^2)
\\ \n &=& \frac{W(\overline f,x)W(y,f)+W(\overline f,y)W(x,f) }{|W(\overline f, f)|}+\sO(\epsilon^2)
\\ \n &=& \frac{\overline{W(x ,f)}W(y,f)+\overline{W(y,f)}W(x,f) }{|W(\overline f, f)|}+\sO(\epsilon^2)
\ea
and    inserting  in     eq.  (\ref{renphiEMT}) leads to, 
\be\label{sm2}
\boxed{   \langle \psi_+ | T_{ab} (x))  | \psi_+ \rangle_{\rm ren}\equiv  \lim_{x  \to x' }   {\sT}_{ab'}  \frac{ \left(\overline{W(x ,f)}W(x',f)+\overline{W(x',f)}W(x,f)\right) }{|W(\overline f, f)|}+\sO(\epsilon^2)}
\ee  
Instead of dealing with the energy momentum tensor, and having in mind an illustrative example of the calculation of fluctuations, we will compute the fluctuations of the simpler quantity $\braket{\psi_{+}|\phi(x)^2|\psi_{+}}_{\rm ren}$. Thus we   consider, 
\ba
\braket{\psi_{+}|\phi(x)^4|\psi_{+}}_{\rm ren}&\equiv& \lim_{x_1,x_2, x_3\to x}\braket{\psi_{+}|:\phi(x)\phi(x_1)\phi(x_2)\phi(x_3): |\psi_{+}},
\ea
The  result is 
\ba\label{filipu}
\braket{\psi_{+}|\phi(x)^4|\psi_{+}}_{\rm ren} &=&\sO(\epsilon^2),
\ea
as  the expectation value of the normal ordered product of 4 scalar field operators in the  (to leading order) one particle state $\ket{f}\equiv\phi(f)\ket{0}$ vanishes. 
We are interested in calculating the fluctuations for points $x\notin J^+({\rm support}(f))$.
 The previous calculations imply that 
\be
\boxed{\braket{\psi_{+}|\phi(x)^2|\psi_{+}}_{\rm ren} =2\frac{|W(f,x)|^2}{W(f,\overline f)}+\sO(\epsilon^4).}
\ee
\be
\boxed{\braket{\psi_{+}|\phi(x)^4|\psi_{+}}_{\rm ren}-\braket{\psi_{+}|\phi(x)^2|\psi_{+}}_{\rm ren}^2\approx-\braket{\psi_{+}|\phi(x)^2|\psi_{+}}_{\rm ren}^2 \approx- 4\frac{|W(x, f)|^4}{|W(\overline f,f)|^2} +\sO(\epsilon^4),}
\ee
where the approximate sign encodes the fact that we are neglecting corrections of order $\epsilon^2$. Hence, the state after detection has large $\phi^2(x)$ quantum fluctuations. In addition they have are negative definite. 
Thus   again  we face    where  according to the criteria discussed in   \cite{Perez:2025tvg}  should be    taken as one  for which  semiclassical   analysis should not be trusted.

Even when it does not contribute to the leading contributions to the fluctuations (as seen in the previous calculations) it will be useful to calculate the next to leading order of $\braket{\psi_{+}|\phi(x)^4|\psi_{+}}_{\rm ren}$ as it will play a role in the following discussion of the case where no detection is made. Building on \eqref{filipu} and using \eqref{pitu} we have
\ba
\n \braket{\psi_{+}|\phi(x)^4|\psi_{+}}_{\rm ren}&\equiv& \lim_{x_1,x_2, x_3\to x}-\frac{\epsilon^2}{6}\frac{\braket{0|\phi(\overline f) : \phi(x)\phi(x_1)\phi(x_2)\phi(x_3) :  {[\phi(f) \bullet\phi(\overline f)\bullet\phi(f)}]_T|0} +c.c.}{|W(\overline f,f)|} +\sO(\epsilon^4)\\
&=& \lim_{x_1,x_2, x_3\to x}-\frac{\epsilon^2}{6}\frac{\left(\overline{W(x,f)} W(x_1,f) \overline{W(f,x_2)}  W(x_3,f)+c.c.\right)+ {\rm perm.}(x,x_1,x_2,x_3)}{|W(\overline f,f)|} +\sO(\epsilon^4)\n\\
&=&-{4\epsilon^2}\frac{\left(\overline{W(x,f)}\, \overline{W(f,x)}  W(x,f)^2+c.c.\right)}{|W(\overline f,f)|}+\sO(\epsilon^4).
\ea
Thus, if ${x\notin D[{\rm supp(f)}]}$ we have
\be\label{f4}
\boxed{\braket{\psi_{+}|\phi(x)^4|\psi_{+}}_{\rm ren}=-{8\epsilon^2}\frac{|W(x,f)|^4}{|W(\overline f,f)|}+\sO(\epsilon^4).}
\ee

   
%
 
 \subsubsection{Case 2: The Unruh-DeWitt detector does not click}
  
We now consider the case where the detector is not exited when a local observation is made.  Ignoring for the moment the  detail account of both the process by which this  state  reduction  is  thought to  have taken place,  and  the broader conceptual framework  chosen to  address the measurement problem,   limiting the present discussion to a  generic textbook  recipe where by upon  observation the state  of the filed  is  transformed  into  the corresponding projection. The state of the scalar field after detection (to next to leading order in $\epsilon$) is
\ba\label{tweni5}
\ket{\psi_{\rm -}}&=&\frac{\braket{-|\psi_{\rm out}}}{|\!|\!\braket{-|\psi_{\rm out}}\!|\!|} =  {\sN}_- \left[{\ket{0}-\frac{\epsilon^2}{2}  \int \overline{f(y)} f(x) T\left[\phi(y)\phi(x)\right] \ket{0} dx^4 dy^4+ sO(\epsilon^4)}\right]\\ \n 
&=&  {\sN}_- \left[{\ket{0}-\frac{\epsilon^2}{2} \left[\phi(\overline f)\bullet \phi(f)\right]_T \ket{0} + \frac{\epsilon^4}{4!} \left[\phi(\overline f)\bullet \phi(f)\bullet \phi(\overline f)\bullet \phi(f)\right]_T \ket{0} +\sO(\epsilon^6)}\right],
\ea
 where   $ {\sN}_-=1/|\!|\!\braket{-|\psi_{\rm out}}\!|\!|$  is  the normalization factor
 \be \label{nene} {\cal N}_-=\frac{1}{\sqrt{1-{\epsilon^2}W(f, \overline f)+\cdots}}=1+\frac{\epsilon^2}{2} W(f, \overline f)+\sO(\epsilon^4), \ee  
 where one needs to use that $W_T(f,\overline f)+\overline{W_T(f,\overline f)
}=2W(f,\overline f)$.
The probability for such an observation is
\be\label{pm}
p_{-}\equiv |\!|\!\braket{\psi_-|\psi_{\rm out}}\!|\!|^2=1-{\epsilon^2}W(f, \overline f).
\ee
%
%

We next  consider the  corresponding quantum   fluctuations of $\braket{\psi_{-}|\phi(x)^2|\psi_{-}}_{\rm ren}$.    Thus we are interested in
\ba\label{penible}
\braket{\psi_{-}|\phi(x)^2|\psi_{-}}_{\rm ren}&\equiv& \lim_{x\to y}\braket{\psi_{-}|:\phi(x)\phi(y): |\psi_{-}}. 
\ea
For this calculation we will need the state to order $\epsilon^2$. From \eqref{tweni5} and \eqref{nene} we have
\be\label{piano}
\ket{\psi_{-}}= \left(1+\frac{\epsilon^2}{2} W(f,\overline f)+\sO(\epsilon^4)\right)\left(\ket{0} -\frac{\epsilon^2}{2} \left[\phi(\overline f)\bullet \phi(f)\right]_T \ket{0} + \frac{\epsilon^4}{4!} \left[\phi(\overline f)\bullet \phi(f)\bullet \phi(\overline f)\bullet \phi(f)\right]_T \ket{0} +\sO(\epsilon^6)\right).
\ee
Substituting in \eqref{penible} one obtains, 
\ba
\braket{\psi_{-}|\phi(x)\phi(y)|\psi_{-}}_{\rm ren} &=& \n -\frac{\epsilon^2}{2}\int dz^4 dw^4\ \left( {  \overline{f(z)} f(w) \braket{0|:\phi(x)\phi(y): T[\phi(z)\phi(w)] |0}  }+c.c.\right)+\sO(\epsilon^4)
 \\ \n &=& - \frac{\epsilon^2}{2}\left(W(x, f)W(y, \overline f)+W(x, \overline f)W(y,  f)+c.c.\right)+\sO(\epsilon^4)\\
 \n &=& - \frac{\epsilon^2}{2}\left(W(x, f)\overline{W(f, y)}+\overline{W(f,x)}W(y,  f)+c.c.\right)+\sO(\epsilon^4).
 \ea
 \be\label{sm3}
\boxed{   \langle \psi_- | T_{ab} (x))  | \psi_- \rangle_{\rm ren} \equiv -\frac{\epsilon^2}2 \lim_{x  \to x' }   { {\sT}_{ab'}  \left(W(x, f)\overline{W(f, x')}+\overline{W(f,x)}W(x',  f)+c.c.\right) }+\sO(\epsilon^4)}
\ee

\ba
\braket{\psi_{-}|\phi(x)^2|\psi_{-}}_{\rm ren} &=& \n \lim_{x\to y}  -\frac{\epsilon^2}{2}\int dz^4 dw^4\ \left( {  \overline{f(z)} f(w) \braket{0|:\phi(x)\phi(y): T[\phi(z)\phi(w)] |0}  }+c.c.\right)+\sO(\epsilon^4)
 \\ \n &=& -\lim_{x\to y}  \frac{\epsilon^2}{2}\left(W(x, f)W(y, \overline f)+W(x, \overline f)W(y,  f)+c.c.\right)+\sO(\epsilon^4)
 \\  &=& -\epsilon^2\left( {\overline{W(f,x)} W(x, f) + {W(f,x)} \overline{W(x, f)}}\right)+\sO(\epsilon^4).
\ea
Let us now calculate $\braket{\psi_{-}|\phi(x)^4|\psi_{-}}_{\rm ren}$  which is defined as:
\ba
\braket{\psi_{-}|\phi(x)^4|\psi_{-}}_{\rm ren}&\equiv& \lim_{x_1,x_2, x_3\to x}\braket{\psi_{-}|:\phi(x)\phi(x_1)\phi(x_2)\phi(x_3): |\psi_{-}}.
\ea
From \eqref{piano} we observe that the leading contribution to $\braket{\psi_{-}|\phi(x)^4|\psi_{-}}_{\rm ren}$ comes from the $\epsilon^4$ order, replacing in the previous equation we find,
\ba
\braket{\psi_{-}|\phi(x)^4|\psi_{-}}_{\rm ren}&\equiv& \lim_{x_1,x_2, x_3\to x} \frac{\epsilon^4}{4} \bra{0} \left[\phi(\overline f)\bullet \phi(f)\right]_T :\phi(x)\phi(x_1)\phi(x_2)\phi(x_3):  \left[\phi(\overline f)\bullet \phi(f)\right]_T \ket{0}+\\
\n &+& \frac{\epsilon^4}{4!} \left(\bra{0}  :\phi(x)\phi(x_1)\phi(x_2)\phi(x_3): \left[\phi(\overline f)\bullet \phi(f)\bullet \phi(\overline f)\bullet \phi(f)\right]_T \ket{0}+c.c\right) +\sO(\epsilon^8).
\ea
Using the Wick theorem the result is:
\ba
\braket{\psi_{-}|\phi(x)^4|\psi_{-}}_{\rm ren}= 6{\epsilon^4} W(\overline f, x)W(f,x)W(x, \overline f) W(x,f)+{\epsilon^4} \left( W(x,\overline f) W(x, f) W(x,\overline f) W(x,f) +c.c\right) +\sO(\epsilon^8).
\ea
Evaluating  this for points  $x\notin J^+({\rm supp(f)})$ leads to
\ba
\braket{\psi_{-}|\phi(x)^4|\psi_{-}}_{\rm ren}={8\epsilon^4}|W(x,f)|^4+\sO(\epsilon^6)=-\frac{p_+}{p_-}\braket{\psi_{+}|\phi(x)^4|\psi_{+}}_{\rm ren}, \ea
where we used \eqref{pm},  and \eqref{f4}. Note that the last equality verifies the validity of the no-signaling-theorem.
Again,   for  $x\notin J^+({\rm supp(f)})$  we obtain
\be
\boxed{\braket{\psi_{-}|\phi(x)^2|\psi_{-}}_{\rm ren} =-2\epsilon^2 |W(f,x)|^2+\sO(\epsilon^4).}
\ee
\be
\boxed{\braket{\psi_{-}|\phi(x)^4|\psi_{-}}_{\rm ren}-\braket{\psi_{-}|\phi(x)^2|\psi_{-}}_{\rm ren}^2 = 4\epsilon^4
 |W(x,f)|^4+\sO(\epsilon^6)=\braket{\psi_{-}|\phi(x)^2|\psi_{-}}_{\rm ren}^2+\sO(\epsilon^6).}
\ee
Thus  we have a situation  in  which the energy  momentum  fluctuations  are   large ( i.e.  of the same order of magnitude  as the  corresponding expectation value) and thus,   one  where  according to the criteria discussed in   \cite{Perez:2025tvg}  should be    taken as one  for which  semi-classical   analysis should not be trusted.

We  remark  here  that  as  discussed in \cite{Garcia-Chung:2021map}  the renormalized  expectation values  in (\ref{renphiEMT+}) as well as in (\ref{renphiEMT-}) differ from the corresponding  quantity  in the Minkowski vacuum   even in regions that  are  outside the causal  support of the   detector  ( i.e..  regions  outside  of  $J^{+} ( \gamma)$ where   $ \gamma $ is the world line of the detector  or more  precisely  the  support of  $f$ ),  a   situation that,  in principle, seems to  raise the  possibility of a  prediction of  faster than light  signaling.   

\section{The Wick theorem with normal orderings}

Here we prove that in the presence of normal ordering one  can use the Wick theorem in the usual fashion by simply excluding all contractions among fields inside the normal ordering symbols. 

We recall that the Wick theorem states that 
\ba\braket{0| \phi_1 \cdots  \phi_{2n}| 0}=\sum_{p(2n)} \braket{0|\phi_{p^1_1}\phi_{p^1_2}|0} \braket{0|\phi_{p^2_1}\phi_{p^2_2}|0} \cdots \braket{0|\phi_{p^{n}_1}\phi_{p^{n}_2}|0},\ea
where the sum runs over all ordered pairs $p(2n)=\{(p_1^1,p_2^1), (p_1^2,p_2^2),\cdots, (p^n_1,p^n_1)\}$ formed from the ordered set $\{1,2,\cdots, j, j+1, \cdots, 2n\}$. 
We start with the simplest case with two field operators inside the normal ordering. Using that $:\!\phi_j\phi_{j+1}\!:\equiv \phi_j\phi_{j+1}- \braket{0|\phi_j\phi_{j+1}|0} \mathbf{1}$, we have:   
\ba\braket{0| \phi_1 \cdots \phi_{j-1} :\!\phi_j\phi_{j+1}\!: \phi_{j+2}\cdots \phi_{2n}| 0}&=&\braket{0| \phi_1 \cdots \phi_{j-1} \phi_j\phi_{j+1} \phi_{j+2}\cdots \phi_{2n}| 0} \\ && -\braket{0|\phi_j\phi_{j+1}|0}  \braket{0| \phi_1 \cdots \phi_{j-1} \phi_{j+2}\cdots \phi_{2n}| 0}. \n \ea
By applying the Wick theorem to both terms on the right hand side---expressing the multiple field correlation function in terms of 2-point functions---we see that all terms involving a contraction between the fields inside the normal ordering symbol cancel, symbolically
\ba{\braket{0| \phi_1 \cdots \phi_{j-1} :\!\phi_j\phi_{j+1}\!: \phi_{j+2}\cdots \phi_{2n}| 0}=\sum_{p(2n)/(j,j+1) } \braket{0|\phi_{p^1_1}\phi_{p^1_2}|0} \braket{0|\phi_{p^2_1}\phi_{p^2_2}|0} \cdots \braket{0|\phi_{p^{n}_1}\phi_{p^{n}_2}|0},}\ea
where the sum runs over all ordered pairs $p(2n)=\{(p_1^1,p_2^1), (p_1^2,p_2^2),\cdots, (p^n_1,p^n_1)\}$ formed from the ordered set $\{1,2,\cdots, j, j+1, \cdots, 2n\}$ that exclude the pair $(j,j+1)$.
%
%

Similarly,  the case with 4 field operators  inside the normal ordering symbol ( making use the so-called Wick theorem which amounts to using the canonical commutation relations for creation and annihilation operators in the Fock representation associated with $\ket{0}$) we  have: 
\ba
 :\! \phi_{1} \phi_2\phi_{3} \phi_{4} \!: =  \phi_{1} \phi_2\phi_{3} \phi_{4} && -:\phi_{1} \phi_2: \braket{0|\phi_{3} \phi_{4}|0}-:\phi_{3} \phi_4: \braket{0|\phi_{1} \phi_{2}|0}-:\phi_{1} \phi_3: \braket{0|\phi_{2} \phi_{4}|0}\n \\
 &&-:\phi_{2} \phi_3: \braket{0|\phi_{1} \phi_{4}|0}-:\phi_{1} \phi_4: \braket{0|\phi_{2} \phi_{3}|0}-:\phi_{2} \phi_4: \braket{0|\phi_{1} \phi_{3}|0} \n\\ 
 && -\braket{0|\phi_{1} \phi_2|0} \braket{0|\phi_{3} \phi_{4}|0}\mathbf{1}-\braket{0|\phi_{1} \phi_3|0} \braket{0|\phi_{2} \phi_{4}|0}\mathbf{1}-\braket{0|\phi_{2} \phi_3|0} \braket{0|\phi_{1} \phi_{4}|0}\mathbf{1}.
\ea
Thus,
\ba{\braket{0| \phi_1 \cdots \phi_{j-1} :\!\phi_j\phi_{j+1}\phi_{j+2}\phi_{j+3}\!: \phi_{j+2}\cdots \phi_{2n}| 0}=\!\!\!\!\!\! \sum_{p(2n)/p(j,j+1,j+2,j+3)} \!\!\!\!\!\!\!\!\! \braket{0|\phi_{p^1_1}\phi_{p^1_2}|0} \braket{0|\phi_{p^2_1}\phi_{p^2_2}|0} \cdots \braket{0|\phi_{p^{n}_1}\phi_{p^{n}_2}|0},}\ea
where now the sum runs over all ordered pairs $p(2n)=\{(p_1^1,p_2^1), (p_1^2,p_2^2),\cdots, (p^n_1,p^n_1)\}$ formed from the ordered set $\{1,2,\cdots, j, j+1, \cdots, 2n\}$ that exclude all pairs formed from the subset $\{j,j+1,j+2,j+3\}$.
%
The proof can be extended to arbitrary number of fields inside the normal ordering symbol. However, the explicit expressions we have derived here are all we need in the bulk of the paper.

\section{The no signalling theorem}

According to the theory of measurement any local measurement can be modeled (as we did in the previous section) by a unitary evolution of a coupled system involving the apparatus and the measuring device \footnote{This restriction is crucial as arbitrary local actions on the fields can propagate instantaneously everywhere in the spacetime as the Reeh-Schlieder theorem implies: the statement that the action of local operators in any local region on the Minkowski vacuum are dense in the Fock Hilbert space. }. Such evolution send the density matrix from 
\be
\rho_{\rm out}=U^\dagger( \rho_{\rm in-qft} \otimes \ket{-}\bra{-}) U
\ee
where $\rho_{\rm in-qft}$ is the density matrix representing the initial state of the QFT degrees of freedom, and $\ket{0}$ is the initial state
of the apparatus. Away from the causal future of the location of the apparatus,  local observers are not sensitive to the apparatus state and might choose to describe the density matrix by using 
\ba
\rho_{\rm qft-out}&=&{\rm Tr_{A}}\left[U^\dagger( \rho_{\rm in-qft} \otimes \ket{-}\bra{-}) U\right]=\sum_i \bra{i}U^\dagger( \rho_{\rm in-qft} \otimes \ket{-} \bra{-}) U\ket{i} \n \\
&=& \sum_i K_i^\dagger (\rho_{\rm in-qft}) K_i\ \ \ {\rm with} \ \ \ \sum_i K^\dagger_iK_i =\mathbf{1}_{\rm qft},
\ea
where the last line is called the Kraus decomposition with $K_i=\braket{-|U|i}$, or completely positive trace preserving map.
Now notice that as a consequence of the local causality any local observable $O(A)$ in the region  outside $J^+({\rm supp(f)})$ satisfies (in the interaction picture where we are) that
\be
[U,O(A)]=0=[K_i,O(A)].
\ee
Therefore, the cyclical property  of the trace implies that:
\be
\braket{O(A)}={\rm Tr}\left[U^\dagger( \rho_{\rm in-qft} \otimes \ket{0}\bra{0}) U O(A)\right]={\rm Tr}\left[( \rho_{\rm in-qft} \otimes \ket{0}\bra{0}) O(A)\right]={\rm Tr}\left[( \rho_{\rm in-qft}) O(A)\right],
\ee
which means that  is insensitive to the results of the measurement of  or even whether or not a measurement is taking place.
This is how quantum measurements do not allow faster than light communication. 
\end{appendix}
\end{widetext}

\providecommand{\href}[2]{#2}\begingroup\raggedright\endgroup
%

\end{document}